\documentclass[conference]{IEEEtran}
\IEEEoverridecommandlockouts
\usepackage{amsmath,amssymb,amsfonts}
\usepackage{algorithmic}
\usepackage{graphicx}
\usepackage{textcomp}
\usepackage{xcolor}
\usepackage{pgfplots}
\pgfplotsset{compat=newest}
\newlength\figureheight
\newlength\figurewidth
\usepackage{siunitx}
\usepackage[style=ieee,
backend=biber,		
bibencoding=utf8,	
maxbibnames=99			
]{biblatex}
\bibliography{ref_ma.bib}
\def\BibTeX{{\rm B\kern-.05em{\sc i\kern-.025em b}\kern-.08em
		T\kern-.1667em\lower.7ex\hbox{E}\kern-.125emX}}

\begin{document}
	
	\title{Stability Analysis of an MPC Framework for Estimation and Compensation of Time-Variant Input Delays}
	
		\author{\IEEEauthorblockN{1\textsuperscript{st} Luca Jung}
		\IEEEauthorblockA{\textit{Institute for System Dynamics} \\
			\textit{University of Stuttgart}\\
			Stuttgart, Germany \\
			luca.jung@isys.uni-stuttgart.de}
		\and
		\IEEEauthorblockN{2\textsuperscript{nd} Naoki Uchiyama}
		\IEEEauthorblockA{\textit{Department of Mechanical Engineering} \\
			\textit{Toyohashi University of Technology}\\
			Toyohashi, Japan \\
			uchiyama@tut.jp}
		\and
		\IEEEauthorblockN{3\textsuperscript{rd} Tim Boye}
		\IEEEauthorblockA{\textit{Institute for System Dynamics} \\
			\textit{University of Stuttgart}\\
			Stuttgart, Germany \\
			tim.boye@isys.uni-stuttgart.de}
		\and
		\IEEEauthorblockN{4\textsuperscript{th} Oliver Sawodny}
		\IEEEauthorblockA{\textit{Institute for System Dynamics} \\
			\textit{University of Stuttgart}\\
			Stuttgart, Germany \\
			sawodny@isys.uni-stuttgart.de}
	}
	
	\maketitle
	\begin{abstract}
	Model predictive control (MPC) under time-varying actuator delays poses a fundamental challenge in mechatronic applications, where delays cannot be directly measured and may degrade control performance and compromise system stability. A companion paper introduces a framework combining an Extended Kalman Filter (EKF) for joint state and delay estimation with a delay-compensating linear tracking MPC for systems with time-varying actuator delays, applied to a model of a luffing crane. However, a detailed stability analysis was omitted due to space limitations. Serving as the theoretical counterpart, this paper investigates the closed-loop stability properties of the proposed scheme. By treating the delay estimation error as a bounded disturbance, an Input-to-State Stability (ISS) analysis is developed using a Lyapunov-based approach. Under explicitly stated assumptions regarding prediction-model accuracy, recursive feasibility, and Lyapunov contraction, sufficient conditions for closed-loop stability are established. The results provide a theoretical basis for assessing the robustness of the proposed delay-adaptive MPC framework against bounded delay estimation errors.
	\end{abstract}
	
	
	\section{Introduction}
	Automation in large scale systems is critical for their safe operation.
	In particular, control challenges in heavy machinery are often compounded by time-variant actuator delays, especially when these delays are not static and vary on system states or parameters, i.e. in hydraulic actuators~\cite{Bhagwat.2022,Albrecht.2020}. Because those dynamic time-variant delays lead to a delayed system response in the control system, conventional linear control methods often face severe performance limitations~\cite{richardTimedelaySystemsOverview2003,NormeyRico.2007}; while some linear techniques can account for static delays, highly dynamic time-variant delays typically require advanced nonlinear or optimal control methods. Researchers already proposed several strict MPC strategies to solve this problem with nonlinear systems subject to time delays; Razumikhin or Lyapunov-Krasovskii approaches were used to guarantee closed loop stability~\cite{Reble.2011}. To address dynamic time-variant delays, frequently fuzzy MPC techniques~\cite{Teng.2018} and robust MPC methods~\cite{Li.2010} have been employed. Under varying delays and nonlinear perturbations those methods still provide system stability, but typically their overall control performance is relatively conservative due to worst-case mathematical bounds. Recent studies have moved towards online estimation to dynamically take care of actuator delays. Notable examples include combining Time-Delay-Estimation and incremental MPC formulations for control of robot manipulators~\cite{Wang.2022}, as well as adapting predictive control frameworks explicitly to compensate for actuator delay in vehicle stability systems~\cite{Nahidi.2019}. Despite these advancements, embedding real-time estimation of time-varying actuator delays into a MPC framework remains non-trivial. In a companion conference paper~\cite{jungNovelMPCFramework2026}, Jung et al. proposed a framework combining an Extended Kalman Filter with a linear tracking MPC to simultaneously estimate unknown states and actuator delays and account for them in the receding-horizon optimization problem. However, the detailed algebraic derivation of the system stability had to be omitted due to space constraints of the conference format. Serving as the theoretical counterpart to that work, this paper bridges that gap by presenting the complete closed-loop stability analysis for the proposed MPC architecture.\\
	The rest of this paper is structured as follows. First, the MPC scheme formulated in Part I is briefly recalled. Next, the required theoretical assumptions are presented and Input-to-State Stability (ISS) is established. Finally, by extending the stability proof framework of Berberich et al.~\cite{Berberich.2022}, the main stability theorem and a corollary for practical stability is stated and proven.

	\section{Linear Tracking MPC Formulation}
	In this section for the sake of self-containment, we briefly recall the linear tracking MPC formulation from our companion paper~\cite{jungNovelMPCFramework2026}.
		\subsection{Augmented Plant Dynamics with a Variable Transport Delay}
	To formulate the foundational prediction model, Berberich et al.~\cite{Berberich.2022} consider a general discrete-time nonlinear system of the form
	\begin{equation}
		x_{t+1} = f(x_t,u_t) = f_0(x_t) + B u_t, \label{eq:discrete_nonlinSys}
	\end{equation}
	with $f_0: \mathbb{R}^n \mapsto \mathbb{R}^n,\ B \in \mathbb{R}^{n\times m}$, and output
	\begin{equation}
		y_t = h(x_t,u_t) = h_0(x_t) + D u_t, \label{eq:discrete_nonlinSysOut}
	\end{equation}
	for some $h_0: \mathbb{R}^n \mapsto \mathbb{R}^p$ and $D \in \mathbb{R}^{p\times m}$. 
	To ensure stability of the system, the new proposed MPC design requires information about the estimated variable-time delay $\hat{\tau}$. Therefore, a transport delay element is embedded into the discrete-time delay-free dynamics~\eqref{eq:discrete_nonlinSys} and \eqref{eq:discrete_nonlinSysOut}. The output of the transport delay element and new delayed input
	\begin{align}
		u_{i,t}^{-\hat{d}_t}&=\begin{cases} 
			u_{i,t-{\hat{d}_{i,t}}}  & \text{if } t \ge \hat{d}_{i,t} \\
			0 & \text{if } t < \hat{d}_{i,t} 
		\end{cases}, \label{eq:delay} \\
		\hat{d}_{i,t} &= \max \left( 0, \min \left( \lfloor \hat{\tau}_i/\Delta t \rfloor, d_{i,\mathrm{max}} \right) \right),
	\end{align}
	of the discrete-time delay-free dynamics is defined, where $\hat{d}_{i,t}$ is the estimated discrete delay of its respective actuator channel $i \in \{1,2\}$ at time $t$. In the application example in the companion paper~\cite{jungNovelMPCFramework2026} delay is only considered in the first two of the three actuators, that is why $u_{3,t}^{-\hat{d}_t} = u_{3,t}$. To ensure the dynamic model is affine in $u$ and enable constraints on the input rate, the new input $ v_k = (u_{k+1} -  u_k)/\Delta t$ with the time step width $\Delta t$ is defined. Consequently the augmented state $X \in \mathbb{R}^{10+3}$ is defined as $X=[\begin{matrix}x^\top &u^\top\end{matrix}]^\top$. By incorporating the variable transport delay into the augmented plant dynamics, the input-affine discrete-time delayed dynamics are formulated as
	\begin{align}
		\quad&x_{t+1} = A_{x_t} x_t + B_{x_t} u_t^{\hat{d}_t} + e_{x_t},  \label{eq:dyn_phys1} \\
		\quad&u_{t+1} = u_t + \Delta t v_t, \label{eq:dyn_aug1}\\
		\mathrm{with} \quad& A_{x_t} = \frac{\partial f_d}{\partial x} \biggr\vert_{x_t},\
		B_{x_t} = \frac{\partial f_d}{\partial u} \biggr\vert_{x_t},\\
		\quad& e_{x_t} = f_d(x_t) - A_{x_t}x_t,
	\end{align}
	where the Jacobian matrices $A_{x_t}$ and $B_{x_t}$ are evaluated at the current state $x = x_t$ and the nominal input expansion point $u = 0$. Here, $f_{\mathrm{d}}$ represents the discrete-time delay-free dynamics of the system~\eqref{eq:discrete_nonlinSys} and \eqref{eq:discrete_nonlinSysOut} with no feedthrough in the output. This final state propagation then serves as the prediction model for the MPC scheme.
	
	\subsection{Linear Tracking MPC for Nonlinear Systems subject to Variable Actuator Delay}
	Combining the augmented dynamics with the time delay formulation the complete linear tracking MPC problem evaluated at time step $t$ is formulated as the following optimization problem:
	\begin{align}
		\begin{split}\min_{\substack{\bar{X}(\cdot), \bar{v}(\cdot) \\ X^{\mathrm{s}}(t), v^{\mathrm{s}}(t) \\ y^{\mathrm{s}}(t)}} \ & \sum_{k=0}^{N-1} ( \|\bar{X}_k(t) - X^{\mathrm{s}}(t)\|_{Q_{\mathrm{mpc}}}^2  \\
			& + \|\bar{v}_k(t) - v^{\mathrm{s}}(t)\|_{R_{\mathrm{mpc}}}^2 )  
			+ \|y^{\mathrm{s}}(t) - y^{\mathrm{r}}\|_S^2 \label{eq:mpc_cost} \end{split} \\
		\text{s.t.} \quad & \bar{x}_{k+1}(t) = A_{x_t} \bar{x}_k(t) + B_{x_t} \bar{u}_k^{\hat{d}_t}(t) + e_{x_t}, \tag{\ref{eq:mpc_cost}a} \label{eq:dyn_phys} \\
		& \bar{u}_{k+1}(t) = \bar{u}_k(t) + \Delta t \bar{v}_k(t), \tag{\ref{eq:mpc_cost}b} \label{eq:dyn_aug} \\
		& \bar{u}_{i, k}^{\hat{d}_t}(t) = 
		\begin{cases} 
			\bar{u}_{i, k-\hat{d}_{i,t}}(t) \quad \text{if } k \ge \hat{d}_{i,t} \\
			u_{i}^{\mathrm{hist}}(t + (k-\hat{d}_{i,t}) \Delta t) \quad \text{if } k < \hat{d}_{i,t} \\
			0 \quad \text{if } t + (k-\hat{d}_{i,t}) \Delta t < 0
		\end{cases} \nonumber \\ 
		&i \in \{1,2\} \tag{\ref{eq:mpc_cost}c} \label{eq:delay2} \\
		& \bar{u}_{3,k}^{\hat{d}_t}(t) = \bar{u}_{3,k}(t), \tag{\ref{eq:mpc_cost}d} \label{eq:no_delay} \\
		& \bar{x}_0(t) = x_t, \quad \bar{x}_N(t) = x^{\mathrm{s}}(t), \tag{\ref{eq:mpc_cost}e} \label{eq:init_term} \\
		& \bar{X}_k(t) \in \mathbb{X}, \quad \bar{v}_k(t) \in \mathbb{V}, \quad k \in \mathbb{I}_{[0, N-1]}, \tag{\ref{eq:mpc_cost}f} \label{eq:bounds} \\
		& (X^{\mathrm{s}}(t), v^{\mathrm{s}}(t)) \in \mathcal{Z}_{\mathrm{Lin}}^{\mathrm{s}}(X_t), \tag{\ref{eq:mpc_cost}g} \label{eq:steady} \\
		& y^{\mathrm{s}}(t) = C X^{\mathrm{s}}(t). \tag{\ref{eq:mpc_cost}h} \label{eq:output}
	\end{align}
	Within this setup, the parameter $u_i^{\mathrm{hist}}$ stores the sequence of previously applied control actions across a past horizon of length $d_{\mathrm{max}}$. The linear steady-state manifold $\mathcal{Z}_{\mathrm{Lin}}^{\mathrm{s}}(X_t)$ is structured analogously to the formulation in~\cite{Berberich.2022}. Under the nominal case of zero delay, this optimization problem corresponds to the optimization problem proposed by Berberich et al~\cite{Berberich.2022}. In particular, positive definite weighting matrices $Q_{\mathrm{mpc}},R_{\mathrm{mpc}},S \succ 0$, ensure uniqueness of the optimal minimizers $X^{*}(t),v^{*}(t),X^{\mathrm{s}*}(t),v^{\mathrm{s}*}(t),y^{\mathrm{s}*}(t)$ and yield the minimum value function $J_N^*(X_t)$, with the associated optimal steady-state offset cost $J_{\mathrm{eq,Lin}}^*(X_t) = \|y^{\mathrm{s}*}(t) - y^{\mathrm{r}}\|_S^2$. In the practical crane operations, however, there exists time delay which is dynamically varying, and reconstructed online using an Extended Kalman Filter, introducing unavoidable estimation inaccuracies. Consequently, the MPC stability guarantees provided in~\cite{Berberich.2022} cease to hold directly, demanding new stability guarantees that explicitly account for state and delay estimation errors.
	
	\section{Stability Guarantees for the Model Predictive Control Framework}
	To theoretically validate the proposed control architecture, it needs to be proven that the closed-loop system remains stable even when the discrete delay estimation error, defined as $\tilde{d}_t = d_t - \hat{d}_t$, is non-zero. By treating this dynamic estimation error as a bounded external disturbance, the nominal exponential stability guarantees~\cite{Berberich.2022} can be formally extended into an Input-to-State Stability (ISS) framework.
	
	\subsection{Fundamental Assumptions for ISS}
	The conditions for the linearization-based MPC~\cite{Berberich.2022} must be adapted to account for the constraints of the actuator dynamics:	
	
	\paragraph*{Assumption 1 (Prediction Horizon Requirements)} 
	To ensure recursive feasibility and uniform controllability under the influence of time delays, the prediction horizon $N$ must strictly exceed the maximum discrete time delay $d_{\max}$. 
	
	\paragraph*{Assumption 2 (Controllability)}
	The linearized system dynamics $(A_{x_t}, B_{x_t})$ are structurally controllable. Combined with the horizon condition in Assumption 1, this guarantees that for any initial state $X_t$ and delay history $u^{\mathrm{hist}}$, there exists a dynamically feasible sequence of control inputs that steers the system to the artificial steady state $X^{\mathrm{s}}$ within the prediction horizon $N$.
	
	\paragraph*{Assumption 3 (Observability and Unique Steady-State)} 
	The linearized system is observable with respect to the measured output $y = CX$. For any physically admissible output reference $y^{\mathrm{r}}$, the steady-state constraints \eqref{eq:steady} and \eqref{eq:output} possess a unique corresponding optimal steady state $X_{\mathrm{Lin}}^{\mathrm{sr}}(X_t)$. This unique mapping ensures that the Lyapunov value function (see Definition 1) is strictly positive definite with respect to the state tracking error.
	
	\paragraph*{Assumption 4 (Smoothness and Lipschitz Continuity)}
	The nonlinear vector field $f(x, u)$ governing the crane dynamics is continuously differentiable. Furthermore, on any compact operating set $\mathbb{X} \times \mathbb{V}$, the function is locally Lipschitz continuous with respect to the delayed control input $u$, possessing a known Lipschitz constant $L_u > 0$.
	
	\paragraph*{Assumption 5 (Actuator Rate Limitations)} 
	The optimization problem strictly enforces the hardware velocity constraints via \eqref{eq:bounds}. Consequently, the physical magnitude of the applied velocity is strictly bounded by a maximum physical limit: $\|v_k(t)\|_2 \le v_{\max}$.
	
	\paragraph*{Assumption 6 (Recursive Feasibility)}
	The MPC optimization problem is assumed to remain recursively feasible within the considered operating region for all admissible delay estimation errors. In particular, the resulting closed-loop trajectories remain within a compact feasible set in which the subsequent Lyapunov bounds and continuity properties hold.
	
	\subsection{ISS Lyapunov Candidate and Bounds}	
	To prove ISS a Lyapunov function candidate is considered of the form
	\begin{equation}
		V(X_t) = J_N^*(X_t) - J_{\mathrm{eq,Lin}}^*(X_t),
	\end{equation}
	where $J_N^*$ and $J_{\mathrm{eq,Lin}}^*$ denote the optimal MPC cost and the optimal steady-state cost of the linearized system, respectively. 
	
	To serve as a valid Lyapunov candidate, Lemma 1 must be satisfied.
	
	\textbf{Lemma 1:} (adapted from~\cite{Berberich.2022})
	\textit{Suppose Assumptions 1--4 hold. For any compact set $Z \in \mathbb{R}^n$, there exist $c_l, c_u,\delta, L_V > 0$ such that the Lyapunov candidate is Lipschitz continuous and satisfies the following bounds:}
	\begin{itemize}
		\item \textbf{Lower Bound:} For all $X_t \in Z$,$$V(X_t) \ge c_l \| X_t - X_{\mathrm{Lin}}^{\mathrm{sr}}(X_t) \|_2^2.$$
		\item \textbf{Local Upper Bound:} For all $X_t \in Z$ satisfying $\| X_t - X_{\mathrm{Lin}}^{\mathrm{sr}}(X_t) \|_2 \le \delta$,$$V(X_t) \le c_u \| X_t - X_{\mathrm{Lin}}^{\mathrm{sr}}(X_t) \|_2^2.$$
	\end{itemize}
	
	The existence of the lower bound $c_l$ follows directly from the strict positive definiteness of the weighting matrices $Q_{\mathrm{mpc}}$ and $R_{\mathrm{mpc}}$, combined with Assumption 3. The existence of the upper bound $c_u$ is guaranteed by Assumption 1 and 2; because a feasible sequence to the target exists within the horizon $N$, the optimal cost is bounded from above by the finite cost of that feasible sequence. Furthermore, because the prediction model is affine, the constraints are polyhedral, and the stage cost is strictly convex, the optimization problem constitutes a strictly convex multi-parametric Quadratic Program (mpQP). It is a standard property of mpQPs that the resulting optimal value function is Lipschitz continuous on bounded feasible sets, guaranteeing the existence of the Lipschitz constant $L_V$. The Lyapunov bounds, one-step contraction condition, and recursive feasibility assumptions are assumed to hold uniformly for all admissible estimated discrete delays. Furthermore, variations in the estimated delay are assumed not to introduce additional increases in the Lyapunov function beyond those accounted for by the stated prediction-error bound.
	
	\subsection{1-Step Prediction Error and Delay Disturbance Bound}
	To establish ISS, the mismatch between the internal prediction model \eqref{eq:dyn_phys} and \eqref{eq:dyn_aug} and the physical evolution of the plant must be expressed mathematically. Operating as a 1-step Receding Horizon Controller, the optimal input applied at time $t$ yields a predicted extended state $\bar{X}_1(t) = [\begin{matrix}\bar{x}_1(t)^\top& \bar{u}_1(t)^\top\end{matrix}]^\top$. At the same time, the physical plant evolves to the true extended state $X_{t+1} = [\begin{matrix}x_{t+1}^\top& u_{t+1}^\top\end{matrix}]^\top$.
	
	Based on the discrete-time nonlinear plant dynamics, the true nonlinear state transition relies on the actual discrete delay $d_t$ and is written as
	\begin{equation}
		x_{t+1} = f(x_t, u_{t-d_t}).
	\end{equation}
	On the other hand, the prediction model defined in~\eqref{eq:dyn_phys} relies on the linearized dynamics and the historical input extracted via~\eqref{eq:delay2} using the estimated delay $\hat{d}_t$:
	\begin{equation}
		\bar{x}_1(t) = A_{x_t} x_t + B_{x_t} u_{t-\hat{d}_t} + e_{x_t}.
	\end{equation}
	
	Based on the integration constraint \eqref{eq:dyn_aug}, both the prediction and the physical plant apply identical control updates such that $u_{t+1} = u_t + \Delta t v_0^*(t) = \bar{u}_1(t)$. Consequently, the error in the extended state isolates purely to the nonlinear plant state mismatch:
	\begin{equation}
		X_{t+1} - \bar{X}_1(t) = \begin{bmatrix} x_{t+1} - \bar{x}_1(t) \\ 0 \end{bmatrix}.
	\end{equation}
	
	According to Proposition 1 in \cite{Berberich.2022}, the state-dependent model mismatch caused by the linearization is bounded by $c_X \| x - \tilde{x} \|_2^2$. Because the prediction at $k=0$ is evaluated exactly at the expansion point ($x = x_t$ and $\tilde{x} = x_t$), this state-dependent linearization error evaluates strictly to zero. Consequently, the mismatch isolates entirely to the input-dependent components.
	
	Because the nonlinear plant is not affine with respect to the input $u$, evaluating the linear prediction model at the historical input $u_{t-\hat{d}_t}$ inherently introduces a higher-order Taylor remainder. Furthermore, the prediction model utilizes the simplified offset $e_{x_t} = f_d(x_t) - A_{x_t} x_t$, leaving the linear input term uncompensated. To rigorously bound this mismatch without breaking the structure of the ISS framework, the following practical assumption is introduced.
	
	\paragraph*{Assumption 4.1 (Bounded Prediction Model Mismatch)} 
	Within the considered compact operating set $\mathbb{X}\times\mathbb{V}$, the one-step prediction error is assumed to satisfy
	\begin{equation}
		\| X_{t+1} - \bar{X}_1(t) \|_2 \le L_u v_{\max} \Delta t |\tilde{d}_t|. \label{eq:ass4_bound}
	\end{equation}
	This assumption requires that the prediction model exactly reproduces the plant's one-step evolution when the delay estimation error is zero. 
	The subsequent ISS analysis is restricted to operating conditions for which this property hold.
	
	Under this assumption, the single-step state prediction error can be explicitly upper-bounded using the Lipschitz continuous evaluation of the nonlinear vector field at the true and estimated delayed inputs:
	\begin{equation}
		\begin{split}
			\| X_{t+1} - \bar{X}_1(t) \|_2 \le \| f(x_t, u_{t-d_t}) - f(x_t, u_{t-\hat{d}_t}) \|_2 \\
			\le L_u \| u_{t-d_t} - u_{t-\hat{d}_t} \|_2. \label{eq:pred_err}
		\end{split}
	\end{equation} 
	
	Relying on Assumption 5, and given that the historical input sequence $u^{\mathrm{hist}}$ was generated by the same rate-constrained MPC formulation at previous time steps, the maximum variation between any two inputs in the history buffer is bounded as follows,
	\begin{equation}
		\| u_{t-d_t} - u_{t-\hat{d}_t} \|_2 \le v_{\max} \Delta t |\tilde{d}_t|.
	\end{equation}
	
	Substituting this limitation into \eqref{eq:pred_err} yields a formal bound on the single-step state prediction error
	\begin{equation}
		\| X_{t+1} - \bar{X}_1(t) \|_2 \le L_u v_{\max} \Delta t |\tilde{d}_t| := \gamma(|\tilde{d}_t|),
		\label{eq:iss_disturbance_bound}
	\end{equation}
	acting as the external disturbance for the ISS framework. Because the system parameters $L_u, v_{\mathrm{max}}, \Delta t > 0$, $\gamma(\cdot)$ can be embedded into a continuous strictly increasing linear function passing through the origin, thereby acting as a valid class $\mathcal{K}_\infty$ bounding function for the discrete disturbance.
	
	\subsection{Derivation of the ISS Dissipation Inequality}
	To prove Input-to-State Stability, the final step is to show that the Lyapunov function candidate decreases over a one-step propagation. Therefore, relying on the ISS Lyapunov function defined in Lemma 1, the difference $V(X_{t+1}) - V(X_t)$ must be explicitly bounded.
	
	To derive this bound, the difference is separated into a predicted descent and a model mismatch component by adding and subtracting $V$ evaluated at the predicted state $\bar{X}_1(t)$. 
	\begin{equation}
		\begin{split}
			V(X_{t+1}) - V(X_t) &= \underbrace{V(\bar{X}_1(t)) - V(X_t)}_{\text{Predicted Descent}} \\
			& + \underbrace{V(X_{t+1}) - V(\bar{X}_1(t)}_{\text{Model Mismatch}}). 
		\end{split} \label{eq:iss_split}
	\end{equation}
	
	\paragraph{Part 1: The Predicted Descent}
	In the absence of the delay estimation error, the prediction model perfectly aligns with the nominal linear tracking MPC framework established by Berberich et al.~\cite{Berberich.2022}. Proposition 2 in \cite{Berberich.2022} establishes that over an $n$-step horizon, the nominal Lyapunov function strictly contracts on a local sublevel set $V(X_t) \le V_{\max}$. Because this control scheme implements a 1-step receding horizon controller, it is explicitly assumed that this nominal contraction holds at each individual timestep. The multi-step contraction property established in~\cite{Berberich.2022}, does not necessarily imply a one-step contraction. Therefore, as an additional sufficient condition for the present ISS analysis, we assume that the proposed Lyapunov function satisfies a one-step contraction condition within the considered local feasible region. individual timestep. This assumption is supported by the authors' practical observations, which note
	that updating the model at every step in a 1-step scheme often yields superior closed-loop performance and minimizes the influence of prediction errors. Specifically, there exists a factor $0 < c_V < 1$ such that the following inequality holds.
	\begin{equation}
		V(\bar{X}_1(t)) - V(X_t) \le (c_V - 1)V(X_t).
	\end{equation}
	Applying the lower bound established in Lemma 1, this guarantees the predicted descent is quadratically bounded by the tracking error
	\begin{equation}
		V(\bar{X}_1(t)) - V(X_t) \le -(1 - c_V) c_l \| X_t - X_{\mathrm{Lin}}^{\mathrm{sr}}(X_t) \|_2^2. \label{eq:nominal_descent}
	\end{equation}
	
	\paragraph{Part 2: The Model Mismatch}
	By Lemma 1, the Lyapunov function $V$ is locally Lipschitz continuous on compact feasible sets with a known Lipschitz constant $L_V > 0$. This implies 
	\begin{equation}
		\begin{split}
			V(X_{t+1}) - V(\bar{X}_1(t)) &\le L_V \| X_{t+1} - \bar{X}_1(t) \|_2\\
			&\overset{\eqref{eq:iss_disturbance_bound}}{\le} L_V \gamma(|\tilde{d}_t|).
		\end{split} \label{eq:model_mismatch}
	\end{equation}
	
	\paragraph{The ISS Inequality}
	Finally, substituting the derived bounds \eqref{eq:nominal_descent} and \eqref{eq:model_mismatch} into the Lyapunov difference~\eqref{eq:iss_split}, yields the discrete-time ISS dissipation inequality
	\begin{equation}\begin{split}
		V(X_{t+1}) - V(X_t) \le \\
		-(1 - c_V) c_l \| X_t - X_{\mathrm{Lin}}^{\mathrm{sr}}(X_t) \|_2^2 + L_V \gamma(|\tilde{d}_t|). \label{eq:diss_ie1}
	\end{split}
	\end{equation}
	
	Defining the class $\mathcal{K}_\infty$ function $\alpha_3(s) := (1 - c_V) c_l s^2$ for a non-negative scalar argument $s \ge 0$ achieves the standard ISS formulation
	\begin{equation}
		\begin{split}
		V(X_{t+1}) - V(X_t) \le \\
		- \alpha_3(\| X_t - X_{\mathrm{Lin}}^{\mathrm{sr}}(X_t) \|_2) + L_V \gamma(|\tilde{d}_t|), \label{eq:diss_ie}
	\end{split}
	\end{equation}
	This formulation rigorously satisfies the standard dissipation conditions required for an ISS Lyapunov function. Furthermore, this inequality demonstrates that the system's tracking cost strictly decreases as long as the predicted stage cost outweighs the disturbance injected by the delay estimation error, formalizing the ISS property.
	
	\vspace{0.3cm}
	\noindent \textbf{Lemma 2 (ISS under Delay Estimation Error)}
	\\
	\textit{Suppose Ass. 1--5 and 4.1 hold. Given the tracking MPC formulation \eqref{eq:mpc_cost} subject to an actuator velocity limit $v_{\mathrm{max}}$ and a step width $\Delta t$, the closed-loop is Input-to-State Stable with respect to the discrete delay estimation error $\tilde{d}_t = d_t - \hat{d}_t$. Specifically, the trajectory of the state $X_t$ satisfies:}
	\begin{equation}
		\begin{split}
		\| X_t - X_{Lin}^{\mathrm{sr}} \|_2 \le \\
		\beta(\| X_0 - X_{Lin}^{\mathrm{sr}} \|_2, t) + \sigma \left( \sup_{k \in [0, t)} |\tilde{d}_k| \right),
		\end{split}
	\end{equation}
	\textit{where $\beta \in \mathcal{K}\mathcal{L}$ and $\sigma \in \mathcal{K}_{\infty}$. Because the stage cost decreases at each step where the tracking error exceeds the disturbance, the system asymptotically converges to a bounded region around the optimal reachable target.}
	
	\subsection{Asymptotic Convergence to the Target Reference}
	Lemma 2 guarantees that $X_t$ converges to the optimal reachable steady state $X_{\mathrm{Lin}}^{\mathrm{sr}}(X_t)$ as the delay estimation error vanishes. To complete the stability statement, it must be formally shown that this optimal internal state converges to the physical control objective $y^{\mathrm{r}}$. Recall from the optimization problem \eqref{eq:mpc_cost} that the optimal steady-state cost $$J_{\mathrm{eq,Lin}}^*(X_t) = \min_{(X^{\mathrm{s}}, v^{\mathrm{s}}) \in \mathcal{Z}_{\mathrm{Lin}}^{\mathrm{s}}(X_t)} \| C X^{\mathrm{s}} - y^{\mathrm{r}} \|_S^2.$$
	isolates the tracking penalty. 
	Because the internal prediction model is a local approximation, converging to the linear target $X^{\mathrm{sr}}_{\mathrm{Lin}}$ does not inherently guarantee convergence to the actual target $X^{\mathrm{sr}}$. To bridge this gap, the distance between the nonlinear steady state and the optimal reachable steady state of the linearized dynamics must be structurally bounded.
	
	\paragraph*{Assumption 7 (Steady-State Equivalence Bounds)}
	Following the theoretical framework for linearization-based MPC established in \cite{Berberich.2022}, it is assumed that for any compact set $\mathbb{X}$ containing the steady-state manifold, there exist constants $c_{eq,1}, c_{eq,2} > 0$ such that for any state $X_t \in \mathbb{X}$, the true distance to the nonlinear optimal reachable steady state $X^{\mathrm{sr}}$ is mathematically bounded by the distance to the linearized optimal reachable steady state $X_{\mathrm{Lin}}^{\mathrm{sr}}(X_t)$:
	\begin{equation} \label{eq:ass6_bounds}
		\begin{split}
		c_{eq,1} \| X_t - X_{\mathrm{Lin}}^{\mathrm{sr}}(X_t) \|_2^2 \le \| X_t - X^{\mathrm{sr}} \|_2^2 \le \\
		 c_{eq,2} \| X_t - X_{\mathrm{Lin}}^{\mathrm{sr}}(X_t) \|_2^2.
		\end{split}
	\end{equation}
	
	To ensure that the minimization of $J_{\mathrm{eq,Lin}}^*(X_t)$ successfully drives the target error to zero (i.e., $C X_{\mathrm{Lin}}^{\mathrm{sr}} = y^{\mathrm{r}}$), a standard reachability condition is also required.
	
	\paragraph*{Assumption 8 (Reachability)}
	Following the conditions outlined by Berberich et al., it is assumed that for any $X_t \in \mathbb{X}$, the target setpoint $y^{\mathrm{r}}$ is reachable under the linearized dynamics, meaning that $C X_{\mathrm{Lin}}^{\mathrm{sr}}(X_t) = y^{\mathrm{r}}$. Furthermore, to ensure recursive feasibility, the unique physical steady-state and input pair $(X^{\mathrm{sr}}, v^{\mathrm{sr}})$ corresponding to this setpoint must lie strictly within the interior of the admissible constraint sets $\mathrm{int}(\mathbb{X} \times \mathbb{V})$.
	
	Under Assumption 8, the target setpoint is fully reachable by the linearized dynamics. Because the tracking weight matrix is strictly positive definite ($S \succ 0$), the unique minimum of the steady-state tracking cost evaluates exactly to zero:
	\begin{equation}
		\| C X_{\mathrm{Lin}}^{\mathrm{sr}}(X_t) - y^{\mathrm{r}} \|_S^2 = 0 \implies C X_{\mathrm{Lin}}^{\mathrm{sr}}(X_t) = y^{\mathrm{r}}.
	\end{equation}
	While this ensures that the optimal artificial target matches the reference, the physical plant must converge to the nonlinear equilibrium $X^{\mathrm{sr}}$. This critical link is guaranteed by the equivalence bounds established in Assumption 7, which directly yields the main stability theorem of the proposed control architecture.
	
	\vspace{0.3cm}
	\noindent \textbf{Theorem 1 (Stability and Asymptotic Tracking of the Delay-Compensated MPC)} \nopagebreak \\ 
	\textit{Suppose Assumptions 1--8 hold. The delay-compensated MPC scheme \eqref{eq:mpc_cost} applied to the physical system~((1)-(4)) guarantees Input-to-State Stability (ISS) with respect to the delay estimation error $\tilde{d}_t$. If $\tilde{d}_t \to 0$ it holds that}
	\begin{equation}
		\lim_{t \to \infty} y(t) = y^{\mathrm{r}}.
	\end{equation}
	
	\textit{Proof:} As the delay estimator asymptotically converges to the true time delay ($\tilde{d}_t \to 0$), the disturbance bound vanishes ($\gamma(|\tilde{d}_t|) \to 0$). The closed-loop state asymptotically converges to the linear optimal reachable steady state ($\lim_{t \to \infty} \| X_t - X_{\mathrm{Lin}}^{\mathrm{sr}}(X_t) \|_2 = 0$). By Assumption 7, this strictly forces the physical state to the true nonlinear equilibrium ($\lim_{t \to \infty} X_t = X^{\mathrm{sr}}$). Consequently, by Assumption 8, the physical output of the crane system perfectly tracks the target reference.
	
	While Theorem 1 assumes perfect convergence of the delay estimator, the established Input-to-State Stability (ISS) property inherently guarantees robustness against persistent, bounded estimation errors.
	
	\vspace{0.3cm}
	\noindent \textbf{Corollary 1 (Practical Stability under Bounded Estimation Error)} \\
	\textit{Suppose the EKF delay estimation error does not vanish completely, but remains ultimately bounded such that:}
	\begin{equation}
		\limsup_{t \to \infty} |\tilde{d}_t| \le \tilde{d}_{\max},
	\end{equation}
	\textit{for some small constant estimation error bound $\tilde{d}_{\max} > 0$. Then there exists $\epsilon \in \mathcal{K}_\infty$ such that:}
	\begin{equation}
		\limsup_{t \to \infty} \| y(t) - y^{\mathrm{r}} \| \le \epsilon(\tilde{d}_{\max}).
	\end{equation}
	
	\textit{Proof:} Under the ISS dissipation inequality, the state tracking cost decreases strictly outside a neighborhood of the target where the state error penalty outweighs the bounded disturbance $L_V \gamma(\tilde{d}_{\max})$. Consequently, the physical state $X_t$ converges to a robust, positively invariant set around the true equilibrium $X^{\mathrm{sr}}$. Then the ultimate tracking error is bounded by a strictly increasing class-$\mathcal{K}_\infty$ function of the maximum estimation error. Therefore, small steady-state deviations in the delay estimation are physically tolerated by the MPC scheme, yielding bounded, practical tracking without destabilizing the crane dynamics.
	
	This completes the theoretical validation. By treating the dynamically varying delay mismatch as a bounded disturbance, the framework satisfies the derived stability conditions.
	
	\section{Conclusion}
	In this paper, we presented a stability analysis of the delay-adaptive MPC scheme introduced in a companion paper~\cite{jungNovelMPCFramework2026}. By treating the delay estimation error as a bounded disturbance, an Input-to-State Stability (ISS) analysis was developed based on a Lyapunov function approach. Building upon the stability framework of Berberich et al.~\cite{Berberich.2022}, sufficient conditions for closed-loop stability were established under assumptions regarding prediction-model accuracy, recursive feasibility, and one-step Lyapunov contraction. The analysis indicates that the proposed MPC framework can maintain stability in the presence of bounded delay estimation errors, provided that the stated conditions are satisfied. Furthermore, asymptotic reference tracking can be achieved when the delay estimation error converges to zero under the additional steady-state equivalence and reachability assumptions. These results complement the simulation-based evaluation presented in the companion paper~\cite{jungNovelMPCFramework2026} and provide a theoretical basis for understanding the stability properties of the proposed delay-compensating MPC scheme.
	
	\section{Acknowledgment}
	The authors acknowledge the use of artificial intelligence (Gemini) to assist with language polishing, code debugging, and checking the algebraic proofs. The authors reviewed all outputs and take full responsibility for the final content and integrity of this work.	
	
	\printbibliography[heading=bibintoc]
	
\end{document}